\documentclass[letterpaper]{article} 
\usepackage{aaai2027}  
\usepackage[hyphens]{url}  
\usepackage{graphicx} 
\usepackage{natbib}  
\usepackage{caption} 
\usepackage{algorithm}
\usepackage{algorithmic}
\usepackage{amsmath} 
\usepackage{multirow}
\usepackage{amssymb}
\usepackage{newfloat}
\usepackage{listings}
\DeclareCaptionStyle{ruled}{labelfont=normalfont,labelsep=colon,strut=off} 
\floatstyle{ruled}
\newfloat{listing}{tb}{lst}{}
\floatname{listing}{Listing}

\usepackage{booktabs}

\title{SRDF: A Benchmark for Stereo Reconstruction Deepfake Detection}

\author{
    Xiaoxuan Guo\textsuperscript{\rm 1,2},
    Jiayi Zhou\textsuperscript{\rm 2},
    Yuankun Xie\textsuperscript{\rm 3},
    Zihan Ma\textsuperscript{\rm 4},
    Changhao Zhang\textsuperscript{\rm 2},
    Hengyan Huang\textsuperscript{\rm 1},
    Xiaoying Huang\textsuperscript{\rm 1},
    Haonan Cheng\textsuperscript{\rm 1}\corresponding,
    Long Ye\textsuperscript{\rm 1},
    Qin Zhang\textsuperscript{\rm 1}
}
\affiliations{
    \textsuperscript{\rm 1}Communication University of China, Beijing, China\\
    \textsuperscript{\rm 2}Ant Group, Hangzhou, China\\
    \textsuperscript{\rm 3}The Hong Kong Polytechnic University, Hong Kong SAR, China\\
    \textsuperscript{\rm 4}Xi'an Jiaotong University, Xi'an, China\\
    xiaoxuanguo@mails.cuc.edu.cn, haonancheng@cuc.edu.cn
}

\begin{document}

\maketitle

\begin{abstract}
Mono-to-stereo (M2S) systems can reconstruct spatial audio from genuine mono speech, creating a forensic threat in which speech content remains authentic while its spatial provenance is generatively altered. Existing audio deepfake benchmarks largely focus on monaural synthesis and overlook the authenticity of inter-channel spatial relationships. To address this gap, we introduce \textbf{SRDF}, a paired benchmark for Stereo Reconstruction Deepfake Detection, containing 88,993 physically captured stereo segments and 622,951 reconstructions from seven heterogeneous M2S systems, with source-disjoint and unseen-generator evaluation protocols. Experiments expose a pronounced generalization challenge: AASIST increases from 0.026\% EER on seen generators to 9.689\% on unseen ones, while direct Stereo-Mel modeling further degrades unseen EER to 15.361\%. To explicitly expose inter-channel forensic evidence, we introduce \textbf{TCSE}, which combines inter-channel level differences with a unit-circle representation of phase differences that preserves phase periodicity. With an AASIST backend, TCSE achieves 3.323\% unseen-generator EER, demonstrating substantially stronger unseen-generator robustness than direct Stereo-Mel modeling on SRDF.
\end{abstract}

\begin{links}
    \link{Code}{https://github.com/yangchunmian123/SRDF}
    \link{Datasets}{https://hf.co/datasets/yangchunmian123/SRDF}
\end{links}

\section{Introduction}
\begin{figure}[t]
    \centering
    \includegraphics[width=\columnwidth]{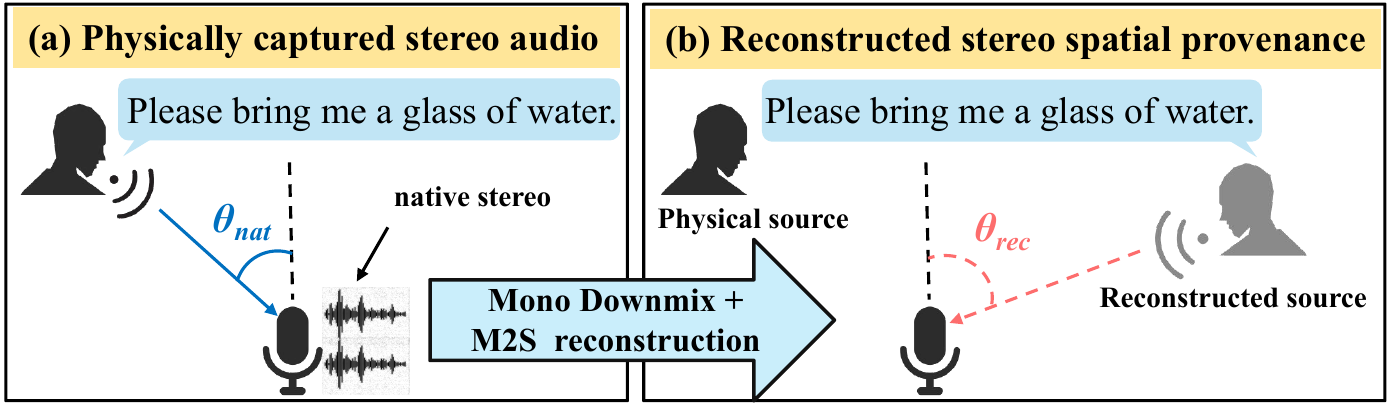}
    \caption{Illustration of stereo reconstruction deepfakes. (a) Physically captured stereo audio with native source direction $\theta_{\mathrm{nat}}$. (b) After mono downmix and M2S reconstruction, the same speech content can exhibit a different apparent spatial direction $\theta_{\mathrm{rec}}$.}
    \label{fig:juanshou}
\end{figure}

Recent advances in generative audio systems have enabled not only high-fidelity speech synthesis but also the reconstruction of stereo and spatial audio from monaural recordings~\cite{liang2025binauralflow,sun2025both}. In parallel with the growing deployment of spatially aware audio systems, the authenticity of spatial cues has become an emerging security concern. For example, embodied agents, robotic assistants, and forensic audio analysis systems may rely on inter-channel spatial relationships to infer where a sound originates and to associate an acoustic event with a physical location. However, recent mono-to-stereo (M2S) systems can synthesize plausible spatial relationships from a single-channel recording~\cite{gao20192,levkovitch2024zero}, enabling a new type of audio manipulation where the speech content remains authentic while its perceived spatial origin is generatively reconstructed. As illustrated in Fig.~\ref{fig:juanshou}, a source physically captured from direction $\theta_{\mathrm{nat}}$ can be reconstructed with an apparent direction $\theta_{\mathrm{rec}}$. Such manipulation challenges a fundamental assumption in stereo audio forensics: whether the observed spatial evidence originates from physical capture or from generative reconstruction.

This new forensic setting raises two key challenges. \textbf{First, there is no  benchmark for stereo reconstruction deepfake detection.} Existing speech deepfake benchmarks mainly cover monaural TTS/VC attacks~\cite{kim2021conditional,qian2019autovc,yamagishi2021asvspoof,yi2022add,muller2024mlaad}, while spatial-audio datasets~\cite{sarabia2023spatial,shimada2023starss23} are designed primarily for localization and spatial learning rather than forensic verification. As a result, the robustness of current detectors to M2S reconstruction, particularly under source and generator shifts, remains unknown. \textbf{Second, it remains unclear how inter-channel forensic evidence should be represented for robust detection of unseen M2S systems.} Different reconstruction systems synthesize spatial relationships through heterogeneous generation and conditioning mechanisms, so artifacts effective for known generators may not transfer to unseen ones. Moreover, simply providing both audio channels does not guarantee that a detector explicitly models the spatial relationships between them.

To address the first challenge, we introduce \textbf{SRDF}, a large-scale paired benchmark for Stereo Reconstruction Deepfake Detection. SRDF contains 88,993 physically captured stereo speech segments from CHiME-6~\cite{barker2018fifth} and EasyCom~\cite{donley2021easycom}, each reconstructed by seven heterogeneous M2S systems, yielding 622,951 spoofs and 711,944 samples in total. Its paired construction fixes the underlying speech source while varying the reconstruction process. We further establish a strict source-disjoint protocol and a complementary full unseen-generator stress test, separating source-disjoint evaluation from held-out-generator stress testing. Benchmark characterization further reveals substantial generator-dependent differences in channel correlation, level relationships, phase dispersion, and frequency-dependent spatial patterns, with no obvious shared signature under the examined statistics. These findings motivate explicit evaluation under unseen reconstruction mechanisms.

Experiments on SRDF reveal two important findings. First, direct transfer from a representative conventional speech deepfake detector performs poorly, while benchmark-trained monaural detectors exhibit large performance gaps between seen and unseen generators. Second, a direct stereo-Mel baseline does not outperform its monaural AASIST counterpart, whereas explicit inter-channel modeling provides substantially stronger unseen-generator performance. Based on a controlled analysis of inter-channel spatial cues, we identify inter-channel level difference (ILD) and inter-channel phase difference (IPD) as effective complementary evidence for M2S reconstruction detection. We further note that conventional wrapped IPD introduces an artificial discontinuity at the $\pm\pi$ boundary. To address the second challenge, we introduce \textbf{TCSE} as a spatially grounded reference representation that combines ILD with a unit-circle parameterization of IPD. With an AASIST backend, TCSE achieves 2.332\% overall EER and 3.323\% unseen-generator EER under the strict source-disjoint protocol, yielding the lowest aggregate unseen-generator EER among the evaluated systems.

Our main contributions are summarized as follows:
\begin{itemize}
    \item We formulate \emph{stereo reconstruction deepfake detection} as verifying whether inter-channel spatial relationships originate from physical capture or M2S reconstruction, highlighting spatial provenance as a distinct dimension of audio authenticity.
    \item We introduce \textbf{SRDF}, containing 88,993 native stereo segments and 622,951 spoofs generated by seven heterogeneous M2S systems, together with a strict source-disjoint protocol and a full unseen-generator stress test for evaluating generalization across source and reconstruction-system shifts.
    \item We systematically benchmark monaural and stereo-aware detectors and analyze the contribution of different inter-channel spatial cues. Based on these findings, we introduce \textbf{TCSE} as a spatially grounded reference representation combining ILD with unit-circle-parameterized IPD, achieving the lowest aggregate unseen-generator EER among the evaluated systems.
\end{itemize}

\section{Related Work}

\subsection{Audio Deepfake Detection and Benchmarks}

Audio deepfake detection mainly targets TTS, VC, and neural speech synthesis. Benchmarks have expanded toward diverse generators, languages, and real-world distortions~\cite{todisco2019asvspoof,frank2021wavefake,yi2023add,wang2024asvspoof,shi2025benchmarking,xie2026add,cheng2025clformer}, while detectors have evolved from handcrafted spectral features to waveform, graph-based, self-supervised, and state-space models~\cite{tak2021end,jung2022aasist,tak2022automatic,xiao2025xlsr}. Despite growing interest in cross-domain and unseen-attack generalization~\cite{muller2022generalize,pascu2024generalisable}, most protocols still treat authenticity as a monaural property.

Related work also converts monaural speech into stereo or binaural signals to expose cross-channel cues for conventional TTS/VC detection~\cite{liu2023betray,liu2024mscr,liu2025hmscf}. In contrast, SRDF treats M2S reconstruction itself as the manipulation: speech content may remain bona fide, while the target is the provenance of the reconstructed inter-channel relationships.

\subsection{Mono-to-Stereo and Spatial Audio Generation}

Mono-to-stereo and binaural generation reconstruct spatial audio from a single-channel recording using visual observations, source locations, or scene information~\cite{morgado2018spatial,gao20192,xu2021visually,richard2021neural,parida2022beyond,lluis2022points2sound}. Recent systems further explore waveform-domain, Fourier-domain, Ambisonic, and diffusion-based generation~\cite{leng2022binauralgrad,lee2023neural,zhang2025diffstereo,zang2024ambisonizer}. These methods are primarily evaluated for reconstruction quality and spatial realism rather than forensic detectability under unseen generators. SRDF instead evaluates whether M2S-reconstructed stereo provenance remains detectable across seen and held-out reconstruction systems.

\begin{figure*}[t]
    \centering
    \includegraphics[width=\textwidth]{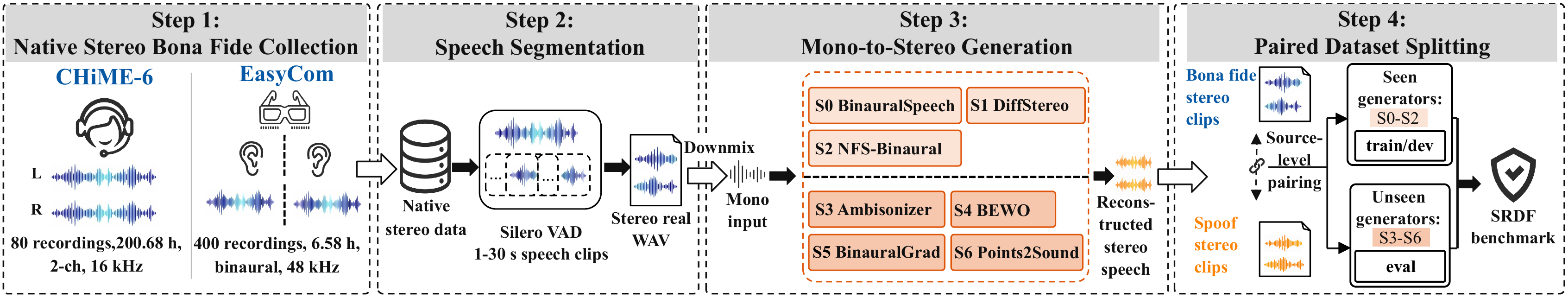}
    \caption{SRDF construction pipeline. Native stereo recordings from CHiME-6 and EasyCom are segmented with Silero VAD, downmixed to mono, and reconstructed by seven M2S generators. S0–S2 are seen generators, while S3–S6 are held out for unseen-generator evaluation. Bona fide and reconstructed samples are paired and split by source recording.}
    \label{fig:benchmark_pipeline}
\end{figure*}

\subsection{Inter-Channel Spatial Modeling}


Inter-channel time, level, and phase differences provide spatial cues for multichannel speech separation, enhancement, and sound source localization~\cite{gu2020enhancing,chen2021multichannel,wang2024ipdnet}. Existing approaches extract spatial features such as inter-channel level difference (ILD) and inter-channel phase difference (IPD)~\cite{chen2021multichannel,wang2024ipdnet}, or learn spatial interactions from multichannel waveforms or complex time--frequency representations~\cite{gu2020enhancing,quan2024spatialnet}. Cosine--sine parameterizations of IPD preserve its periodic structure~\cite{chen2021multichannel}. However, these representations were developed primarily for signal reconstruction or spatial estimation, leaving their forensic utility for distinguishing physical stereo capture from generative reconstruction largely unexplored. Since wrapped-scalar phase introduces an artificial discontinuity at the wrapping boundary, we study established inter-channel cues and topology-consistent phase encoding for unseen M2S detection.

\section{Stereo Reconstruction Deepfake Benchmark}
\label{sec:benchmark}

\subsection{Task and Threat Model}

We define \emph{stereo reconstruction deepfake detection} as a binary classification task that determines whether the inter-channel relationships of a stereo recording originate from physical capture or M2S reconstruction. Given a stereo waveform $\boldsymbol{x}=
[\boldsymbol{x}_{\mathrm{L}},\boldsymbol{x}_{\mathrm{R}}]$,
the detector predicts $y\in\{0,1\}$, where $y=0$ denotes a bona fide stereo recording and $y=1$ denotes an M2S-reconstructed spoof. Unlike conventional speech deepfake detection, the underlying speech content may remain genuine; the detection target is the provenance of its stereo spatial relationships.

We consider an attacker who applies an off-the-shelf M2S system to mono audio and presents the output as native stereo. The detector observes only the stereo waveform, without the source mono, generator identity, conditioning, or metadata. Because M2S may introduce both spatial and incidental acoustic artifacts, we evaluate generalization without restricting the evidence type. We consider complete M2S reconstruction of genuine audio, excluding TTS, voice conversion, and local editing; source localization is outside scope.

\subsection{Benchmark Construction}

Figure~\ref{fig:benchmark_pipeline} summarizes the SRDF construction workflow.

\paragraph{Native stereo collection.}
We construct the bona fide set from physical recordings in CHiME-6~\cite{barker2018fifth} and EasyCom~\cite{donley2021easycom}, retaining a stereo or binaural pair per recording. We select these datasets because they provide physically captured two-channel speech under complementary stereo/binaural recording setups, offering native inter-channel relationships for constructing the bona fide reference. Recordings are standardized to 16~kHz before segmentation. The channels are averaged for Silero VAD~\cite{Silero_VAD}, whose timestamps are synchronously applied to the original channels. We retain 1--30-s segments as 16-kHz, two-channel, 16-bit PCM waveforms.

\paragraph{Paired M2S reconstruction.}
For each native stereo segment $\boldsymbol{x}^{\mathrm{nat}}=[\boldsymbol{x}_{\mathrm{L}},\boldsymbol{x}_{\mathrm{R}}]$, we retain the original waveform as a bona fide sample and derive the mono input as
\begin{equation}
\boldsymbol{x}_{\mathrm{M}}
=
\frac{\boldsymbol{x}_{\mathrm{L}}+\boldsymbol{x}_{\mathrm{R}}}{2}.
\label{eq:downmix}
\end{equation}
The same mono segment is reconstructed by seven M2S systems, yielding seven spoofed counterparts from a shared speech source. This paired design controls the underlying speech content while varying the reconstruction process, enabling reconstruction-specific acoustic and spatial characteristics to be evaluated without changing the source utterance.

To cover heterogeneous reconstruction mechanisms, we employ seven M2S systems: BinauralSpeech (S0)~\cite{richard2021neural}, DiffStereo (S1)~\cite{zhang2025diffstereo}, NFS-Binaural (S2)~\cite{lee2023neural}, Ambisonizer (S3)~\cite{zang2024ambisonizer}, BEWO (S4)~\cite{sun2025both}, BinauralGrad (S5)~\cite{leng2022binauralgrad}, and Points2Sound (S6)~\cite{lluis2022points2sound}. These systems span spatially conditioned binaural synthesis, neural Fourier rendering, diffusion-based stereo generation, and spatial upmixing. We use released checkpoints with generator-specific inference and conditioning, including fixed two-channel decoding for Ambisonizer and a 16-D all-one auxiliary feature for Points2Sound.

\paragraph{Output standardization.}
Generator outputs are standardized to 16-kHz, two-channel, 16-bit PCM WAV files, with excess duration cropped and minor shortfalls retained. Failed outputs are excluded, metadata are reconciled with saved files, and spatial statistics are used only for post-hoc auditing, not sample selection.

\subsection{Benchmark Statistics and Protocols}
\label{sec:benchmark_protocols}

\begin{figure*}[t]
    \centering
    \includegraphics[width=\textwidth]{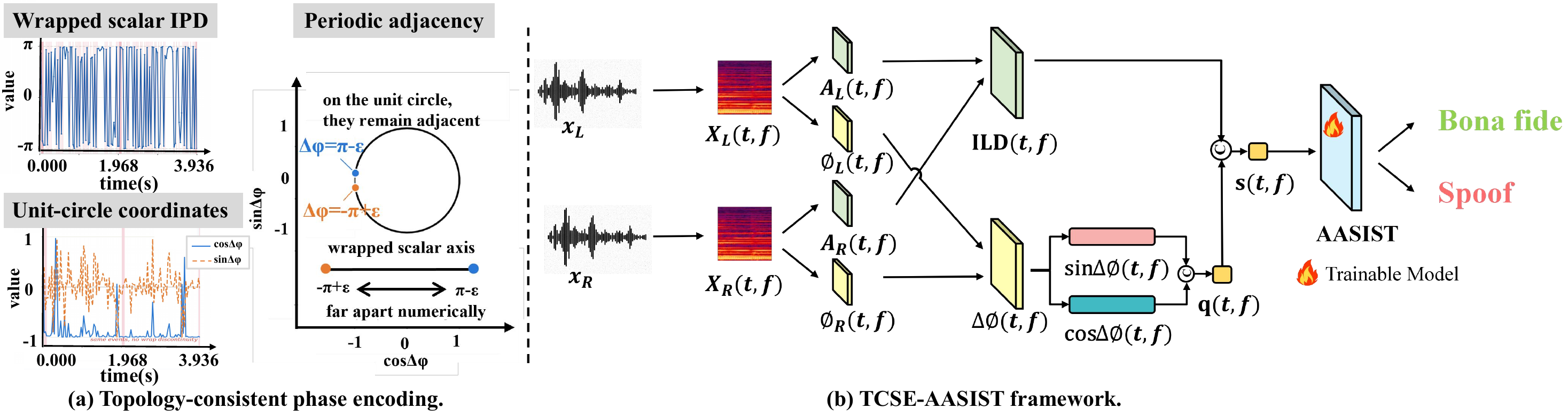}
    \caption{Topology-consistent spatial encoding and the TCSE-AASIST framework. (a) Scalar wrapped IPD introduces an artificial discontinuity around the $\pm\pi$ boundary, while unit-circle coordinates preserve periodic neighborhood structure. (b) The overall TCSE-AASIST pipeline for stereo reconstruction deepfake detection. $\mathrm{C}$ denotes feature concatenation.}
    \label{fig:ipd_topology_motivation}
\end{figure*}

\paragraph{Benchmark statistics.}
The source datasets contain 207.3 hours of native two-channel recordings. After segmentation and duration filtering, SRDF contains 88,993 bona fide stereo segments totaling 109.7 hours, including 86,024 from CHiME-6 and 2,969 from EasyCom. Segment durations range from 1 to 30 seconds, with a mean of 4.44 seconds and a median of 2.70 seconds. Reconstructing every segment with all seven M2S systems yields 622,951 spoofs, resulting in 711,944 samples and 877.5 source-equivalent hours.

\paragraph{Data partition.}
We partition the native data at the source-recording level, yielding 73,756 training, 6,299 development, and 8,938 evaluation source segments; the same assignment is propagated to all corresponding M2S reconstructions.

We designate S0--S2 as \emph{seen} and hold out S3--S6 as \emph{unseen} generators. Bona fide samples and S0--S2 reconstructions form the training and development sets, containing 295,024 and 25,196 samples, respectively. S3--S6 are excluded from optimization and reserved for unseen-generator evaluation.

\section{Method}

\subsection{Design rationale}

In our setting, M2S reconstruction is applied to genuine mono speech, so the underlying speech content can remain unchanged while the inter-channel spatial relationships are generatively reconstructed. We therefore focus on explicit inter-channel spatial evidence. In particular, inter-channel level difference (ILD) characterizes frequency-dependent energy imbalance, while inter-channel phase difference (IPD) describes relative phase alignment.

A key difficulty is that ILD and IPD have different geometric structures. ILD is real-valued, whereas IPD is periodic. Representing IPD as a wrapped scalar in $[-\pi,\pi)$ introduces an artificial boundary at $\pm\pi$, where phases that are adjacent on the circle become numerically distant. As shown in Fig.~\ref{fig:ipd_topology_motivation}(a), this scalar representation produces artificial temporal jumps whenever the phase crosses the wrapping boundary.

Motivated by this mismatch, we adopt a unit-circle parameterization of IPD and combine it with ILD as explicit spatial evidence. We refer to this compact forensic representation as \textbf{Topology-Consistent Spatial Encoding (TCSE)}, which preserves the periodic neighborhood structure of phase while retaining complementary inter-channel level information.

\subsection{Topology-Consistent Spatial Encoding}

Given a stereo waveform
$\boldsymbol{x}=
[\boldsymbol{x}_{\mathrm{L}},\boldsymbol{x}_{\mathrm{R}}]$,
TCSE computes ILD and IPD in the time--frequency domain, maps IPD to unit-circle coordinates, and feeds the resulting spatial representation to AASIST, as shown in Fig.~\ref{fig:ipd_topology_motivation}(b).

\paragraph{Stereo time--frequency decomposition.}
We independently compute the short-time Fourier transform of the two channels:
\begin{equation}
\mathbf{X}_c
=
\operatorname{STFT}(\boldsymbol{x}_c),
\qquad
c\in\{\mathrm{L},\mathrm{R}\},
\label{eq:stft}
\end{equation}
where $\mathbf{X}_c\in\mathbb{C}^{N_t\times N_f}$ denotes the complex STFT matrix, and $X_c(t,f)$ denotes its coefficient at time frame $t$ and frequency bin $f$. The corresponding magnitude and phase are
\begin{equation}
A_c(t,f)=\left|X_c(t,f)\right|,
\qquad
\phi_c(t,f)=\arg X_c(t,f).
\label{eq:mag_phase}
\end{equation}

\paragraph{Topology-consistent spatial encoding.}
The inter-channel level difference is computed as
\begin{equation}
\mathrm{ILD}(t,f)
=
10\log_{10}
\frac{
A_{\mathrm{L}}(t,f)+\varepsilon_{\mathrm{ILD}}
}{
A_{\mathrm{R}}(t,f)+\varepsilon_{\mathrm{ILD}}
},
\label{eq:ild}
\end{equation}
where $\varepsilon_{\mathrm{ILD}}=10^{-9}$ is used for numerical stability. The inter-channel phase difference is
\begin{equation}
\Delta\phi(t,f)
=
\phi_{\mathrm{L}}(t,f)
-
\phi_{\mathrm{R}}(t,f).
\label{eq:ipd}
\end{equation}

No explicit phase wrapping is required for TCSE because the phase difference is directly mapped to periodic unit-circle coordinates:
\begin{equation}
\mathbf{q}(t,f)
=
\left[
\cos\Delta\phi(t,f),
\sin\Delta\phi(t,f)
\right]^{\top}
\in\mathbb{R}^{2}.
\label{eq:unit_circle}
\end{equation}
This parameterization avoids the artificial discontinuity of wrapped scalar phase and preserves phase adjacency around the $\pm\pi$ boundary.

Finally, TCSE concatenates the complementary level and phase components:
\begin{equation}
\mathbf{s}(t,f)
=
\left[
\mathrm{ILD}(t,f),
\cos\Delta\phi(t,f),
\sin\Delta\phi(t,f)
\right]^{\top}
\in\mathbb{R}^{3}.
\label{eq:tcse}
\end{equation}
Stacking $\mathbf{s}(t,f)$ over frequency bins at each time frame yields the TCSE feature sequence $\mathbf{F}_{\mathrm{TCSE}}\in\mathbb{R}^{N_t\times 3N_f}$ used by the detector.

\paragraph{Classification and optimization.}
The original waveform-dependent AASIST front end is bypassed. The TCSE feature sequence is first mapped through
a feature-dimension-dependent linear projection and then fed to the remaining AASIST backend, whose spectral, temporal, heterogeneous graph, pooling, and classification modules are retained. The detector is trained for bona fide/spoof classification using cross-entropy loss.

\begin{table*}[t]
\centering
\small
\setlength{\tabcolsep}{0.8pt}
\renewcommand{\arraystretch}{1.08}

\begin{tabular*}{\textwidth}{@{\extracolsep{\fill}}llc|ccc|ccc|cccc|cc@{}}
\toprule[1.3pt]

\multirow{4}{*}{\textbf{Method}} &
\multirow{4}{*}{\textbf{Pub}} &
\multirow{4}{*}{\shortstack{\textbf{Params}\\\textbf{(M)}}} &
\multicolumn{10}{c|}{\textbf{Strict}} &
\multicolumn{2}{c}{\textbf{Full stress test}} \\

\cmidrule(lr){4-13}
\cmidrule(lr){14-15}

& & &
\multicolumn{3}{c|}{\textbf{Aggregate}} &
\multicolumn{3}{c|}{\textbf{Seen generators}} &
\multicolumn{4}{c|}{\textbf{Unseen generators}} &
\multicolumn{2}{c}{\textbf{Aggregate}} \\

\cmidrule(lr){4-6}
\cmidrule(lr){7-9}
\cmidrule(lr){10-13}
\cmidrule(lr){14-15}

& & &
\textbf{Overall} & \textbf{Seen} & \textbf{Unseen} &
\textbf{S0} & \textbf{S1} & \textbf{S2} &
\textbf{S3} & \textbf{S4} & \textbf{S5} & \textbf{S6} &
\textbf{Overall} & \textbf{Unseen} \\

\midrule

\multicolumn{15}{l}{\textbf{External-data transfer}} \\
XLSR-AASIST & Odyssey'22 & 315.886 &
57.724 & 63.465 & 52.484 &
57.988 & 62.676 & 70.396 &
57.832 & 12.040 & 68.740 & 59.141 &
51.515 & 50.391 \\

\midrule

\multicolumn{15}{l}{\textbf{Benchmark-trained monaural detectors}} \\
RawNet2 & ICASSP'21 & 25.434 &
8.604 & 0.108 & 12.542 &
0.157 & 0.034 & 0.101 &
26.169 & 10.159 & 0.078 & 0.112 &
11.671 & 12.252 \\

Res-TSSDNet & SPL'21 & 0.349 &
9.230 & 0.254 & 13.191 &
0.224 & 0.067 & 0.336 &
20.340 & 18.942 & 2.092 & 0.134 &
12.900 & 13.549 \\

AASIST & ICASSP'22 & 0.298 &
6.769 & 0.026 & 9.689 &
0.056 & \textbf{0.000} & 0.022 &
18.326 & 10.763 & \textbf{0.000} & \textbf{0.000} &
9.245 & 9.725 \\

RawGAT-ST & ASVspoof'21 & 0.441 &
7.101 & 0.090 & 10.125 &
0.168 & 0.011 & 0.056 &
21.705 & \textbf{5.885} & 0.112 & 0.436 &
10.158 & 10.629 \\

XLSR-AASIST (FT) & Odyssey'22 & 315.886 &
9.387 & 0.373 & 14.156 &
0.582 & 0.090 & 0.336 &
21.951 & 23.574 & 0.045 & 6.075 &
12.318 & 12.976 \\

XLSR-AASIST (FR) & Odyssey'22 & 315.886 &
9.954 & 0.272 & 14.671 &
0.347 & 0.134 & 0.302 &
18.942 & 24.357 & 0.034 & 5.482 &
13.726 & 14.410 \\

AMSDF & TIFS'24 & 323.000 &
13.330 & 0.362 & 19.490 &
0.548 & 0.134 & 0.336 &
37.973 & 18.763 & 0.123 & 0.906 &
19.070 & 19.938 \\

XLSR-Mamba & SPL'25 & 317.381 &
12.159 & 0.895 & 17.988 &
1.790 & 0.078 & 0.324 &
34.717 & 19.591 & 0.078 & 0.078 &
15.849 & 16.682 \\

Fake-Mamba & ASRU'25 & 317.000 &
12.277 & 0.097 & 18.497 &
0.067 & 0.022 & 0.134 &
35.858 & 23.786 & 0.011 & 1.231 &
17.508 & 18.375 \\

WaveSP-Net & ICASSP'26 & 319.000 &
11.730 & 0.503 & 17.006 &
0.593 & 0.313 & 0.503 &
22.947 & 29.649 & 0.515 & 3.099 &
16.559 & 17.381 \\

PT-AASIST & AAAI'26 & 316.000 &
15.011 & 0.544 & 23.299 &
0.638 & 0.067 & 0.682 &
52.584 & 24.099 & 0.459 & 1.902 &
22.561 & 23.902 \\

WPT-AASIST & AAAI'26 & 316.000 &
12.126 & 0.459 & 18.326 &
0.604 & 0.213 & 0.503 &
26.717 & 31.472 & 0.257 & 2.238 &
17.842 & 18.785 \\

\midrule

\multicolumn{15}{l}{\textbf{Benchmark-trained stereo-aware detectors}} \\
StereoMel-AASIST & Baseline & 0.349 &
9.769 & 0.056 & 15.361 &
0.045 & 0.011 & 0.067 &
9.521 & 40.289 & 0.000 & 4.330 &
13.446 & 14.252 \\

TCSE-AASIST & Ours & 0.513 &
\textbf{2.332} & \textbf{0.011} & \textbf{3.323} &
\textbf{0.000} & 0.011 & \textbf{0.000} &
\textbf{1.924} & 6.366 & 0.269 & 0.257 &
\textbf{3.178} & \textbf{3.310} \\

\bottomrule[1.3pt]
\end{tabular*}

\caption{Performance on SRDF in terms of EER (\%, $\downarrow$). S0--S2 and S3--S6 denote seen and unseen generators, respectively. The external-transfer XLSR-AASIST is trained on ASVspoof 2019 LA without SRDF adaptation; all benchmark-trained detectors are trained on SRDF. Params reports the total number of parameters, including frozen pretrained backbones.}
\label{tab:detector_transfer}
\end{table*}

\section{Experiments}


\subsection{Experimental Setup}

\begin{figure}[t]
    \centering
    \includegraphics[width=\columnwidth]{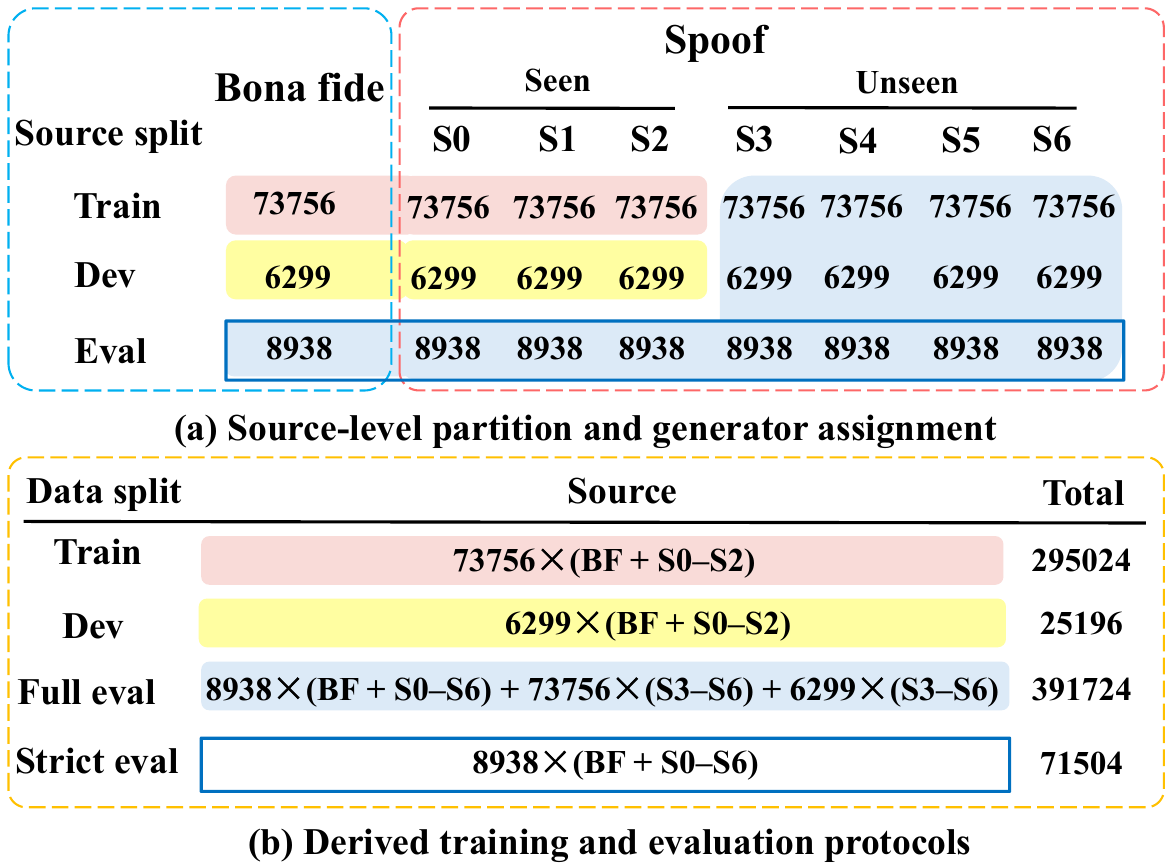}
    \caption{SRDF data partitions and evaluation protocols. (a) Source-level split and seen/unseen generator assignment. (b) Composition of the training, development, strict-evaluation, and full-evaluation sets. BF denotes bona fide samples.}
    \label{fig:protocol}
\end{figure}

\paragraph{Protocols and metrics.}
All SRDF-trained models use the shared train/dev partitions, while the external-transfer baseline is evaluated without SRDF adaptation. The strict protocol evaluates S0--S6 on held-out sources, with S3--S6 also unseen during training; the full stress test additionally includes their train/dev-source reconstructions (Fig.~\ref{fig:protocol}). The same development-EER-selected checkpoint is used for both. We report threshold-independent EER ($\downarrow$), a standard metric in speech anti-spoofing, with Overall, Seen, and Unseen values computed from pooled spoof scores over all generators, S0--S2, and S3--S6, respectively.

\paragraph{Input representations.} For controlled feature analysis, we consider stereo Mel, ILD, wrapped IPD, and a simple wrapped-IPD statistical baseline (Stat.). Stereo Mel concatenates the log-Mel representations of the two channels without explicitly modeling their inter-channel relationship, while ILD is computed according to Eq.~\ref{eq:ild}. For the scalar-IPD baselines, we define the wrapped phase difference as $\psi(t,f)=\operatorname{wrap}_{[-\pi,\pi)}(\Delta\phi(t,f))$. Wrapped IPD directly uses $\psi(t,f)$ as a single real-valued coordinate, whereas Stat. summarizes $\psi(t,f)$ at each frequency bin using its temporal mean and variance:
\begin{equation}
\begin{aligned}
\mu_{\psi}(f)
&=
\frac{1}{N_t}
\sum_{t=1}^{N_t}
\psi(t,f),\\
\sigma_{\psi}^{2}(f)
&=
\frac{1}{N_t}
\sum_{t=1}^{N_t}
\left(
\psi(t,f)-\mu_{\psi}(f)
\right)^{2}.
\end{aligned}
\label{eq:ipd_stat}
\end{equation}
In contrast, TCSE maps $\Delta\phi(t,f)$ to the unit-circle coordinates in Eq.~\ref{eq:unit_circle}, providing a continuous representation of phase periodicity.

The resulting mean and variance are broadcast along the temporal dimension and concatenated with the frame-level features before the AASIST input projection. Stat. is used only as a wrapped-scalar baseline and is distinct from the circular variance used for benchmark characterization in Fig.~\ref{fig:benchmark_characterization}. The unit-circle IPD parameterization used in TCSE is evaluated separately against wrapped IPD.

\paragraph{Compared detectors.}
We evaluate three groups of detectors. \emph{External-data transfer} uses XLSR-AASIST~\cite{tak2022automatic} trained on ASVspoof 2019 LA and directly evaluated on SRDF. \emph{Benchmark-trained monaural detectors} include RawNet2~\cite{tak2021end}, Res-TSSDNet~\cite{hua2021towards}, AASIST~\cite{jung2022aasist}, RawGAT-ST~\cite{tak2021endto}, XLSR-AASIST~\cite{tak2022automatic}, AMSDF~\cite{wu2024audio}, XLSR-Mamba~\cite{xiao2025xlsr}, Fake-Mamba~\cite{xuan2025fake}, WaveSP-Net~\cite{xuan2025wavesp}, PT-AASIST~\cite{xie2026detect}, and WPT-AASIST~\cite{xie2026detect}. All monaural systems receive the downmixed waveform $(x_L+x_R)/2$. For XLSR-AASIST, \emph{FT} denotes end-to-end fine-tuning of both the XLS-R encoder and AASIST backend, whereas \emph{FR} freezes the XLS-R encoder and trains only the downstream detector. \emph{Stereo-aware detectors} include AASIST with concatenated stereo Mel features and TCSE with an AASIST backend. The original model architectures are retained, with model-specific optimization settings adapted for stable SRDF training.

\paragraph{Implementation details.}
TCSE and controlled variants use 4-s, 16-kHz inputs and a 1024-point Hann-windowed STFT with a 512-sample hop. All variants share the same AASIST backend, with only the input projection adapted to feature dimensionality. Training uses class-balanced sampling, cross-entropy loss, and development EER for checkpoint selection. Unless otherwise specified, the main benchmark and controlled-analysis tables report the canonical seed-42 runs. Since phase parameterization is central to TCSE, we additionally evaluate its sensitivity to random initialization over eight seeds, with aggregate results summarized below.

\subsection{Benchmark Characterization and Validation}

\begin{figure*}[t]
    \centering
    \includegraphics[width=\textwidth]{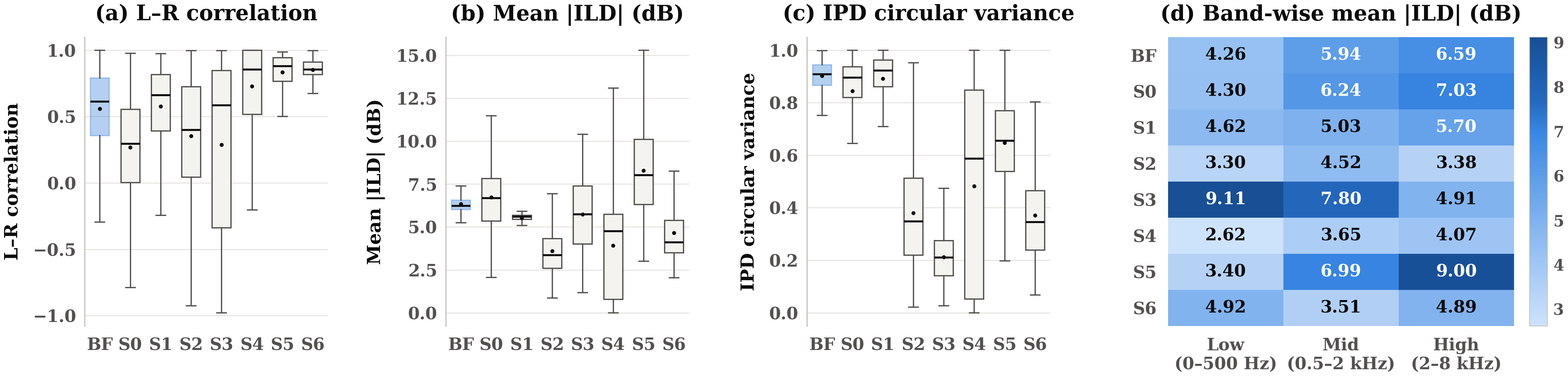}
    \caption{Spatial characterization of SRDF under the strict source-disjoint protocol using 8,938 matched sources. We report (a) L--R correlation, (b) mean absolute ILD, (c) IPD circular variance, and (d) frequency-dependent mean absolute ILD for bona fide (BF) segments and S0--S6. The examined statistics reveal heterogeneous, cue- and frequency-dependent generator characteristics rather than an obvious shared spatial signature.} 
    \label{fig:benchmark_characterization}
\end{figure*}

We characterize SRDF using 8,938 matched sources from the strict source-disjoint protocol. Figure~\ref{fig:benchmark_characterization} shows substantial generator-dependent variation: mean L--R correlation ranges from 0.267 to 0.852, mean absolute ILD from 3.587 to 8.276~dB, and IPD circular variance from 0.212 to 0.891. The differences are cue- and frequency-dependent; for example, S3 and S5 exhibit opposite ILD trends across frequency bands. Thus, the examined statistics reveal heterogeneous spatial characteristics rather than an obvious shared generator signature.

We also examine RMS energy, peak amplitude, clipping ratio, and spectral centroid for potential shortcuts. Although generator-specific shifts exist, the bona fide P5--P95 range overlaps with at least one spoof generator for every examined statistic. Hence, none of these low-level scalar cues universally separates bona fide from reconstructed stereo audio.

\subsection{Overall Benchmark Performance}

Table~\ref{tab:detector_transfer} reports benchmark performance under both evaluation settings. Direct transfer from a representative conventional speech deepfake detector performs poorly: XLSR-AASIST trained on ASVspoof 2019 LA yields 57.724\% EER under the strict source-disjoint protocol. Training monaural detectors on SRDF substantially improves performance on seen generators, but large seen-to-unseen gaps remain. For example, AASIST increases from 0.026\% EER on seen generators to 9.689\% on unseen generators. Similar degradation is observed across multiple benchmark-trained architectures, including SSL-based models, indicating that strong performance on known M2S systems does not necessarily transfer to held-out reconstruction mechanisms.

Direct two-channel spectral modeling does not necessarily improve generalization. AASIST with stereo Mel features obtains 9.769\% overall and 15.361\% unseen EER, compared with 6.769\% and 9.689\% for the benchmark-trained monaural AASIST baseline. In contrast, TCSE-AASIST achieves 2.332\% overall and 3.323\% unseen EER under the strict source-disjoint protocol, and 3.178\% overall and 3.310\% unseen EER under the full unseen-generator stress test. These results motivate explicit modeling of inter-channel relationships rather than relying only on directly concatenated two-channel spectral representations.

Generator-wise results reveal heterogeneous generalization behavior. S3 is challenging for the monaural AASIST baseline, which reaches 18.326\% EER, whereas TCSE-AASIST obtains 1.924\%. Conversely, on S4, RawGAT-ST outperforms TCSE-AASIST (5.885\% vs.\ 6.366\%). Such variation suggests that different M2S systems exhibit different combinations of forensic cues rather than a universal reconstruction artifact. Nevertheless, TCSE-AASIST achieves the lowest aggregate unseen-generator EER among the evaluated systems under both evaluation settings.

\subsection{Analysis of Stereo Spatial Evidence}

\begin{table}[t]
\centering
\small
\setlength{\tabcolsep}{2.5pt}
\renewcommand{\arraystretch}{1}

\begin{tabular}{@{}lcccccc@{}}
\toprule
\textbf{Variant} & \textbf{Mel} & \textbf{ILD} & \textbf{IPD} & \textbf{Stat.} & \textbf{Overall} & \textbf{Unseen} \\
\midrule

\multicolumn{7}{l}{\textbf{Full and leave-one-out}} \\
Full & \checkmark & \checkmark & \checkmark & \checkmark & 5.220 & 8.330 \\
w/o Mel &  & \checkmark & \checkmark & \checkmark & 2.653 & 3.919 \\
w/o ILD & \checkmark &  & \checkmark & \checkmark & 4.456 & 7.149 \\
w/o IPD & \checkmark & \checkmark &  & \checkmark & 5.449 & 8.660 \\
w/o Stat. & \checkmark & \checkmark & \checkmark &  & 7.490 & 11.588 \\

\midrule
\multicolumn{7}{l}{\textbf{Single evidence}} \\
Mel only & \checkmark &  &  &  & 9.769 & 15.361 \\
ILD only &  & \checkmark &  &  & 2.708 & 4.005 \\
IPD only &  &  & \checkmark &  & 5.393 & 8.671 \\
Stat. only &  &  &  & \checkmark & 3.555 & 5.583 \\

\midrule
\multicolumn{7}{l}{\textbf{Pairwise spatial evidence}} \\
ILD + IPD &  & \checkmark & \checkmark &  & 2.554 & 3.846 \\
ILD + Stat. &  & \checkmark &  & \checkmark & 3.293 & 4.912 \\
IPD + Stat. &  &  & \checkmark & \checkmark & 3.659 & 5.547 \\

\midrule
\multicolumn{7}{l}{\textbf{Wrapped vs.\ unit-circle IPD}} \\
\textbf{ILD + IPD (unit circle)} &  & \checkmark & \checkmark &  & \textbf{2.332} & \textbf{3.323} \\

\bottomrule
\end{tabular}

\caption{Controlled analysis of stereo evidence under the strict source-disjoint protocol. All variants use the same AASIST backend. Stat. denotes the temporal mean and variance of wrapped IPD; IPD is scalar-wrapped unless marked as unit circle. EER (\%, $\downarrow$) is reported. The table reports the canonical seed-42 runs.}
\label{tab:spatial_evidence}
\end{table}

\begin{figure}[t]
    \centering
    \includegraphics[width=\columnwidth]{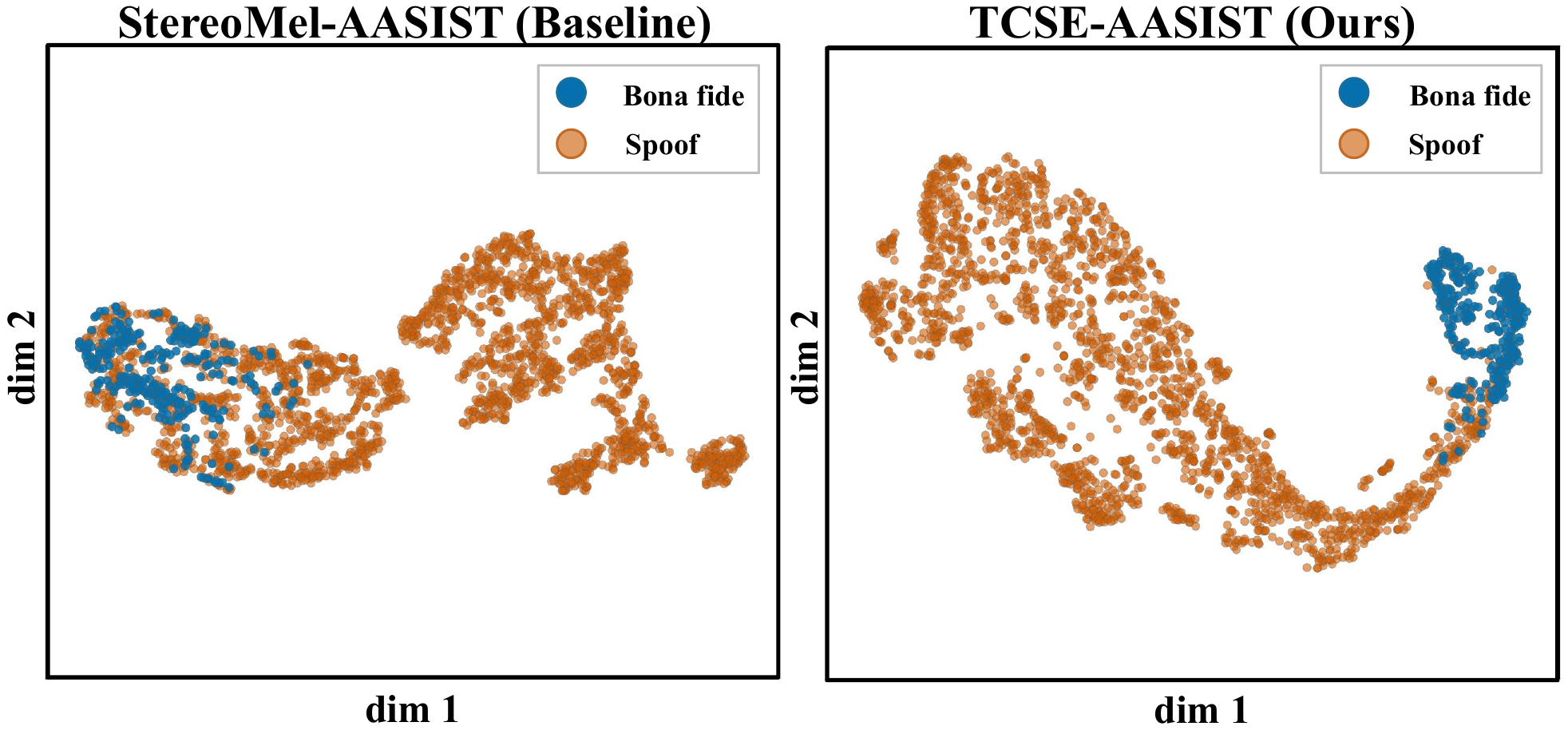}
    \caption{t-SNE visualization of detector embeddings under the strict source-disjoint SRDF evaluation setting. Compared with two-channel Stereo-Mel modeling, TCSE produces a more discriminative organization of bona fide and reconstructed samples, with visibly reduced class overlap across held-out sources, consistent with its lower detection EER.}
    \label{fig:tsne}
\end{figure}

We conduct controlled feature analysis with the same AASIST backend to examine which stereo cues remain effective under held-out M2S generators. As shown in Table~\ref{tab:spatial_evidence}, combining all four representations is not optimal: removing stereo Mel reduces the overall/unseen EER from 5.220\%/8.330\% to 2.653\%/3.919\%. The other leave-one-out variants exhibit different interactions among the cues, suggesting that their contribution cannot be inferred from feature removal alone.

The single- and pairwise-feature results provide a clearer pattern. ILD is the strongest individual cue, achieving 2.708\% overall and 4.005\% unseen EER, while stereo Mel performs substantially worse. Among the explicit spatial combinations, ILD+IPD achieves 2.554\%/3.846\%, slightly improving over ILD alone and the corresponding three-cue representation without Mel. These results suggest that inter-channel level and phase relationships provide complementary forensic evidence and motivate their joint use in TCSE. This advantage is particularly evident on S4, where ILD reduces EER from 40.289\% with Mel alone to 8.660\%, while TCSE further lowers it to 6.366\%. The embedding visualization in Fig.~\ref{fig:tsne} further illustrates this difference. Under the same strict source-disjoint evaluation setting, Stereo-Mel representations exhibit substantial overlap between bona fide and reconstructed samples, whereas TCSE yields a more discriminative organization of the two classes. This qualitative pattern is consistent with the quantitative EER results in Table~\ref{tab:spatial_evidence}.

Finally, in the seed-42 run, replacing wrapped scalar IPD with the unit-circle parameterization used in TCSE reduces the overall EER from 2.554\% to 2.332\% and the unseen-generator EER from 3.846\% to 3.323\%. To assess sensitivity to initialization, we repeat the phase-representation comparison over eight random seeds. Unit-circle and wrapped IPD achieve comparable mean overall EERs ($2.987\pm0.782\%$ vs.\ $2.947\pm0.346\%$), while unit-circle IPD yields a lower median EER (2.819\% vs.\ 2.997\%). Moreover, unit-circle IPD outperforms a same-capacity duplicated-IPD control in seven of eight runs. These results suggest that the seed-42 improvement should not be interpreted as a universal accuracy gain over wrapped IPD; instead, the unit-circle parameterization provides a continuous, topology-consistent phase representation whose behavior cannot be explained merely by increased input dimensionality or projection capacity. We therefore adopt unit-circle-parameterized IPD together with ILD as the final TCSE representation.

\section{Conclusion}

We introduced SRDF, a large-scale benchmark for stereo reconstruction deepfake detection, containing 88,993 native stereo segments and 622,951 M2S-reconstructed spoofs from seven heterogeneous generators. SRDF reveals substantial generator-dependent spatial diversity and a pronounced generalization gap between seen and held-out M2S systems, demonstrating that performance on known reconstruction mechanisms does not necessarily transfer to unseen ones. Controlled analysis further shows that explicit inter-channel level and phase cues provide effective forensic evidence. As a spatially grounded reference, TCSE combines ILD with a unit-circle parameterization of IPD and achieves 2.332\% overall EER and 3.323\% unseen-generator EER under the strict source-disjoint protocol. Under the complementary full unseen-generator stress test, TCSE maintains 3.178\% overall and 3.310\% unseen-generator EER. Future work will extend SRDF to broader recording conditions and spatial manipulations, including partial channel editing and joint content-and-spatial forgery. 

\section*{Acknowledgments}

This work was supported by the Beijing Natural Science Foundation (No. 4252011 and No. L252143), the Fundamental Research Funds for the Central Universities (No. CUC26TD03), and the National Natural Science Foundation of China (Grant No. 62271455). This work was also supported by the Ant Group Research Intern Program.

\bibliography{refs}


\end{document}